\documentclass[
 reprint,
 amsmath,amssymb,
 aps,
]{revtex4-2}

\usepackage{graphicx}
\usepackage{bm}

\usepackage[colorlinks=true, linkcolor=blue,anchorcolor=blue, citecolor=blue,urlcolor=blue]{hyperref}

\begin{document}
\preprint{APS/123-QED}

\title{Twist–Chirality Correspondence in Homobilayers: Reversal of Radial Edelstein Effect and Altermagnetic Spin Splitting}

\author{Weiyi Pan$^{1}$}
\email{Weiyi.Pan@physik.uni-regensburg.de}
\author{Jaroslav Fabian$^{1,2}$}

\affiliation{$^{1}$Institute for Theoretical Physics, University of Regensburg, 93040 Regensburg, Germany\\
$^{2}$Halle-Berlin-Regensburg Cluster of Excellence CCE, Halle, Germany\\
}

\begin{abstract}
We establish when opposite twists in homobilayers produce structural enantiomers and when this relation enforces sign changes in spin-dependent observables. For direct twisting about
a fixed center without interlayer sliding, an improper monolayer
symmetry fixing that center guarantees an improper mapping between
opposite-twist structures. Without such a symmetry, the angles
admitting this mapping form an at most countable set. Mirror-assisted
twisting guarantees the mapping for any parent symmetry, yielding enantiomers for chiral bilayers. For homobilayers with
$D_3$, $D_4$, or $D_6$ symmetry, an enantiomeric relation between
opposite twists enforces a sign change of the purely radial Edelstein
response. First-principles calculations show such reversal in
2H-MoTe$_2$ and no overall sign reversal in SnP$_2$Se$_6$, whose
opposite-twist structures lack the enantiomeric relation. For collinear altermagnets whose opposite-twist
structures are related by a horizontal mirror, twist reversal changes
the sign of the nonrelativistic spin splitting throughout the
two-dimensional Brillouin zone at fixed layer-resolved magnetic order,
as illustrated by 2H-VSe$_2$ and 1T-NiCl$_2$. Our results establish when
twist reversal switches structural chirality and when that switch enforces
spin reversal.
\end{abstract}
\maketitle

\textcolor{blue}{Introduction}——Structural chirality describes structures that cannot be superimposed onto their mirror images through proper rotations and translations, requiring the absence of orientation-reversing spatial symmetries \cite{Chiral1,Chiral2,Chiral3,Yan2024Review}. Enantiomers of opposite handedness can exhibit distinct or even opposite chirality-dependent physical responses despite having identical chemical compositions. Beyond its established importance in chemistry and biology \cite{chiral4,chiral5,chiral6,Chiral7}, structural chirality in inorganic solids can strongly influence optical \cite{optic1,optic2,optic3,optic4}, transport \cite{transport1,transport2,transport3,transport4,twistTheory4}, and spin-related properties \cite{spin1,spin3,REE1}, providing opportunities for tailoring material functionalities. In conventional chiral crystals, however, handedness is often fixed once the structure is formed, making reversible control of chirality-dependent physical properties challenging.

Twisted two-dimensional materials offer a promising route to engineering structural chirality \cite{twistExp1,twistReview1,twistTheory6}. Relative rotation between adjacent layers can break orientation-reversing spatial symmetries and generate chiral structures \cite{twistTheory1,twistTheory2,twistExp4}. Previous experimental and theoretical studies have revealed pronounced chirality-dependent optical, electronic, and spin phenomena in twisted bilayers, including circular dichroism \cite{twistExp1}, excitonic magnetochiral anisotropy \cite{twistExp3}, and electronic transport \cite{Bahamon2024}. These findings establish twisted bilayers as a versatile platform for exploring chirality-dependent physical phenomena. However, generating structural chirality through twisting and reversing chirality by changing the twist angle are fundamentally distinct questions. In particular, opposite twist angles do not necessarily correspond to structural enantiomers. Establishing this correspondence therefore requires a symmetry-guided design principle that identifies the monolayer symmetries and stacking configurations enabling twist-controlled reversal of structural chirality.

Reversing structural chirality in twisted bilayers offers a way to
control spin-dependent properties. The radial Edelstein effect and
altermagnetism are two examples that can be sensitive to structural
handedness through distinct microscopic
mechanisms~\cite{RE1,PhysRevB.110.224418,Xie2026ChiralAM}.
In nonmagnetic bilayers, twisting can generate radial Rashba
spin--orbit fields~\cite{twistTheory5,REE1,REE2,REE3}, enabling
current-induced spin accumulation along the electric-field axis
and extending the conventional tangential Rashba--Edelstein
response~\cite{RE1,RE2}. This provides an electrical means of
controlling the induced spin orientation. In magnetic bilayers,
twisting can lift symmetry-protected spin degeneracies and produce
exchange-driven, momentum-dependent spin splitting without
spin--orbit coupling. In compensated systems, such splitting can
give rise to altermagnetism, which combines momentum-dependent
spin polarization with zero net magnetization and is of interest for
antiferromagnetic spintronics~\cite{twistAM1,twistAM2,twistAM3,twistAM4,twistAM5}.
In suitably designed bilayers, structural handedness can therefore
select the sign of the current-induced spin accumulation or the
nonrelativistic altermagnetic spin splitting. This raises the
question of which symmetry conditions allow twist-induced chirality
reversal to enforce these sign changes.

Here, we establish a symmetry-based framework connecting interlayer twisting and structural chirality in two-dimensional homobilayers. \textcolor{black}{We propose a general symmetry criterion for twist-induced chirality reversal through direct twisting, based on the existence of an improper spatial symmetry with a fixed point on the common twisting axis, providing a unified symmetry criterion for both symmorphic and nonsymmorphic layer groups. To overcome the limitations of direct twisting, we introduce a mirror-assisted twisting scheme that enables structural chirality reversal irrespective of the intrinsic chirality and symmorphicity of the parent monolayer.} We further demonstrate how the resulting enantiomeric relations can enable the reversal of distinct spin properties, focusing on the radial Edelstein response in nonmagnetic systems and nonrelativistic spin polarization in  altermagnets. First-principles calculations on twisted nonmagnetic 2H-MoTe$_{2}$ and SnP$_{2}$Se$_{6}$, as well as altermagnetic 2H-VSe$_{2}$ and 1T-NiCl$_{2}$ bilayers, confirm these predictions. Our findings establish a symmetry-guided route to controlling spin-dependent properties through structural chirality in two-dimensional materials.

\begin{figure}[ht]
\includegraphics[scale = 0.23 ]{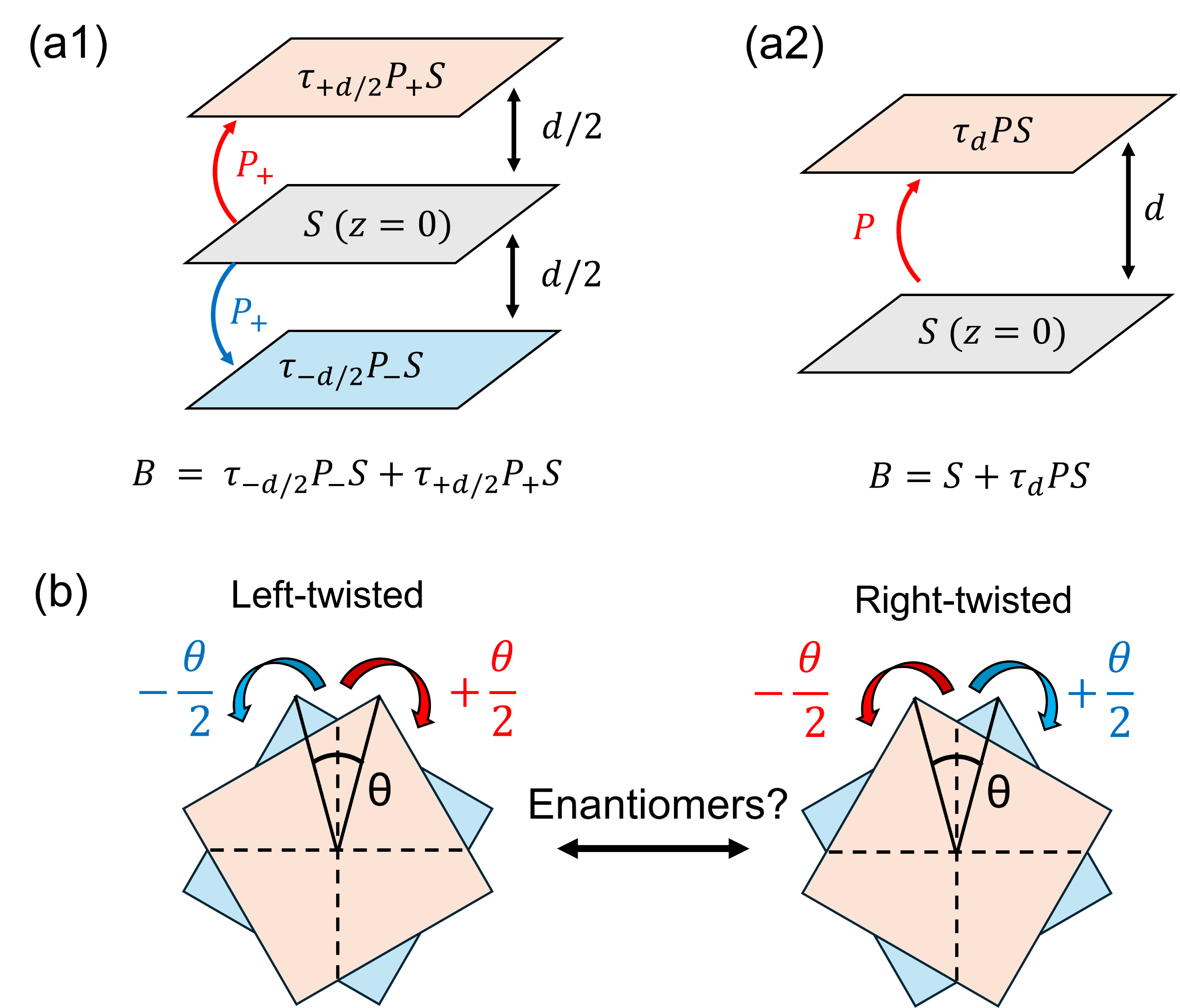}
\caption{\label{1} (a1) Schematic construction of a bilayer from a reference monolayer
$S$ centered at $z=0$. The point-group operations $P_-$ and $P_+$
generate the bottom and top layers, placed at $z=-d/2$ and $z=+d/2$,
respectively, giving $B=\tau_{-d/2}P_-S+\tau_{+d/2}P_+S$.
(a2) In the bottom-layer reference frame, the two layers are
represented by $S$ and $PS$, with $P=P_-^{-1}P_+$, so that
$B=S+\tau_dPS$.
(b) Left and right twists correspond to relative angles $+\theta$
and $-\theta$, respectively. As viewed in the panel, the left twist
rotates the upper layer clockwise and the lower layer counterclockwise,
each by $\theta/2$ about the common axis, with
$P_\pm=C_z(\pm\theta/2)$. Both rotation senses reverse for the right
twist, with $P_\pm=C_z(\mp\theta/2)$. Whether the two configurations
are enantiomers depends on the parent-layer symmetry and stacking.}
\end{figure}

\textcolor{blue}{Reversing the structural chirality by twisting}---We first introduce a unified description of the bilayer geometry, following the previously developed formalism\cite{F1,F2,F3,F4,F5}. Taking the bilayer midplane as \(z=0\), we write the bilayer as
$B=\tau_{-d/2}P_-S+\tau_{+d/2}P_+S$,
where \(S\) is a reference monolayer centered at \(z=0\), \(\tau_a\) denotes a translation by \(a\) along the \(z\) direction, and \(P_\pm\) are the spatial transformations generating the bottom and top layers about a chosen common in-plane origin, without additional interlayer sliding [see Fig.~\ref{1}(a)]. The relative stacking operation in the reference frame of the bottom layer is defined as $P = P_-^{-1}P_+$. For direct twisting, we choose $P_\pm=C_z(\pm\theta/2)$, yielding $P=C_z(\theta)$ and
$B_D(\theta)=\tau_{-d/2}C_z(-\theta/2)S+\tau_{+d/2}C_z(\theta/2)S$ [see Fig.~\ref{1}(b)].

\begin{table*}[t]
\caption{Twist-induced chirality reversal in homobilayers from parent layer
groups Nos.~8--80 under direct twisting ($P=C_z(\theta)$) and
mirror-assisted twisting ($P=C_z(\theta)M_z$). Among achiral
nonsymmorphic groups, type~I has both essential glide reflections
and fixed-point improper symmetries, type~II has only essential
glides, and type~III has only fixed-point improper symmetries.
For chiral bilayers, $\checkmark$ denotes a guaranteed enantiomeric
relation for a suitable fixed common twisting axis, $\times$ denotes
a forbidden relation, and $\times^{*}$ denotes a relation that may
occur at special twist angles or with interlayer sliding
(see Sec.~II\,D of the SM~\cite{SM}).}
\label{tab:twist_chirality}
\centering
\small
\setlength{\tabcolsep}{4pt}
\renewcommand{\arraystretch}{1.15}
\begin{tabular}{@{}llp{0.43\textwidth}cc@{}}
\hline\hline
Monolayer chirality & Layer-group type & Layer-group numbers 
& Direct & Mirror-assisted \\
\hline
Chiral & Symmorphic 
& 8, 10, 19, 22, 49, 53, 65, 67, 68, 73, 76 
& $\times$ & $\checkmark$ \\
Chiral & Nonsymmorphic 
& 9, 20, 21, 54 
& $\times$ & $\checkmark$ \\
Achiral & Symmorphic 
& 11, 13, 14, 18, 23, 26, 27, 35, 37, 47, 50, 51, 
55, 57, 59, 61, 66, 69--72, 74, 75, 77--80 
& $\checkmark$ & $\checkmark$ \\
Achiral & Nonsymmorphic I 
& 16, 17, 24, 28, 29, 31, 32, 36, 38--46, 48, 52, 
56, 60, 62--64 
& $\checkmark$ & $\checkmark$ \\
Achiral & Nonsymmorphic II 
& 12, 25, 30, 33, 34 
& $\times^{*}$ & $\checkmark$ \\
Achiral & Nonsymmorphic III 
& 15, 58 
& $\checkmark$ & $\checkmark$ \\
\hline\hline
\end{tabular}
\end{table*}

We now examine under what symmetry conditions the two opposite-twist configurations, $B_D(\theta)$ and $B_D(-\theta)$, form a pair of structural enantiomers. Assuming that the resulting bilayers are themselves chiral, they form an enantiomeric pair if they are related by an improper spatial operation. For direct twisting, such a relation is guaranteed whenever the parent monolayer possesses an improper spatial symmetry with a fixed point on the common twisting axis, irrespective of the symmorphicity of its layer group. Such fixed-point improper symmetries include mirror reflections, inversion, and roto-reflections. In contrast, for intrinsically chiral monolayers, which possess no improper spatial symmetries, directly twisted bilayers with opposite twist angles cannot form structural enantiomers. More generally speaking, for direct twisting about the same fixed center without additional interlayer
sliding, if no improper symmetry of the parent monolayer fixes that center,
the set of twist angles $\theta$ for which an improper isometry maps
$B_D(\theta)$ onto $B_D(-\theta)$ is at most countable.
These general symmetry criteria are derived in Sec.~II B and D of the SM\cite{SM}.

To facilitate the construction of commensurate twisted bilayers, we focus on parent layer groups Nos.~8--80, corresponding to rectangular, square, and hexagonal Bravais lattices\cite{F1,Gratias2023}. Based on the above symmetry criteria, we classify these layer groups into six classes according to their intrinsic chirality, symmorphicity, and the nature of their improper symmetries (Table~\ref{tab:twist_chirality}). A parent layer group is classified as chiral if it contains only proper spatial operations, and as achiral if it contains at least one improper spatial operation. A layer group is symmorphic if a common origin can be chosen such that all its point-group operations can be represented without accompanying translations, and nonsymmorphic otherwise. Achiral nonsymmorphic groups are further divided into type I, possessing both essential glide reflections and fixed-point improper symmetries; type II, possessing essential glide reflections but no fixed-point improper symmetries; and type III, possessing fixed-point improper symmetries but no essential glide reflections. Here, an essential glide reflection is one that cannot be reduced to a pure mirror reflection by adding a lattice translation and choosing an appropriate origin. For achiral symmorphic groups and nonsymmorphic types I and III, the opposite-twist configurations $B_D(\theta)$ and $B_D(-\theta)$ are guaranteed to form a pair of structural enantiomers, provided that the common twisting axis passes through a fixed point of an improper spatial symmetry of the parent monolayer. For nonsymmorphic groups of type II, $B_D(\theta)$ and $B_D(-\theta)$ do not generally form a pair of structural enantiomers when the twisting axis is kept fixed. An enantiomeric relation may nevertheless be established at special twist angles or by appropriately shifting the twisting axis, the latter being equivalent to interlayer sliding up to a rigid translation (see Section II D in SM \cite{SM}).

The above classification reveals the limitations of direct twisting as a means of reversing structural chirality. Specifically, opposite-twist configurations cannot form structural enantiomers for intrinsically chiral monolayers, and are not generally guaranteed to do so for achiral nonsymmorphic groups of type II. To overcome these limitations, we introduce a mirror-assisted twisting scheme in which the upper layer is taken in the mirror-related configuration \(M_zS\). We choose $P_-=C_z(-\theta/2)$ and $P_+=C_z(\theta/2)M_z$, yielding the relative stacking operation $P=C_z(\theta)M_z$ and the bilayer
$B_M(\theta)=\tau_{-d/2}C_z(-\theta/2)S+\tau_{+d/2}C_z(\theta/2)M_zS$. Because \(M_z\) exchanges the two layer positions, commutes with \(C_z\), and satisfies \(M_z^2=E\), one immediately obtains $M_zB_M(\theta)=B_M(-\theta)$, irrespective of the intrinsic chirality or symmorphicity of the parent monolayer (see section II E in SM \cite{SM}). Thus, mirror-assisted twisting provides a universal route to twist-induced chirality reversal, covering all six classes in Table~\ref{tab:twist_chirality}, without requiring additional interlayer sliding or a special choice of the twisting center, provided that the mirror-related monolayer configuration is physically accessible and the resulting bilayers are chiral.

Having established the general symmetry conditions for twist-induced chirality reversal, one can naturally consider how this structural transformation can be exploited to control spin-dependent responses. Unlike the enantiomeric relation itself, the symmetry-allowed forms of these responses depend on the bilayer point group. For symmorphic parent layer groups, twisting about a common symmetry origin without additional interlayer sliding yields bilayer point groups that remain unchanged across generic twist angles, ensuring the robustness of the symmetry-imposed response forms. In contrast, nonsymmorphic groups may exhibit different bilayer point groups at different twist angles owing to additional translational compatibility conditions, as illustrated in Sec.~II F of the SM\cite{SM}. We therefore focus on symmorphic parent layer groups in the following symmetry-based design of twist-switchable spin responses.

\textcolor{blue}{Twist-switchable radial Edelstein effect}——As the first example, we consider the radial Edelstein effect in nonmagnetic bilayers. While ferroelectric polarization reversal can switch the conventional tangential Rashba–Edelstein response ($\delta S_y=\chi_{yx}E_x$) \cite{FERE1,FERE2,FERE3,FERE4}, the purely radial Edelstein response ($\delta S_x=\chi_{xx}E_x$), with spin accumulation parallel to the electric field, is closely associated with structural chirality \cite{REEE1,REEE2,REEE3,REEE4,REEE5,twistTheory5,REEE7}. However, the typically fixed chirality of conventional crystals makes reversible control of this radial response challenging.

\begin{figure}[ht]
\includegraphics[scale = 0.25 ]{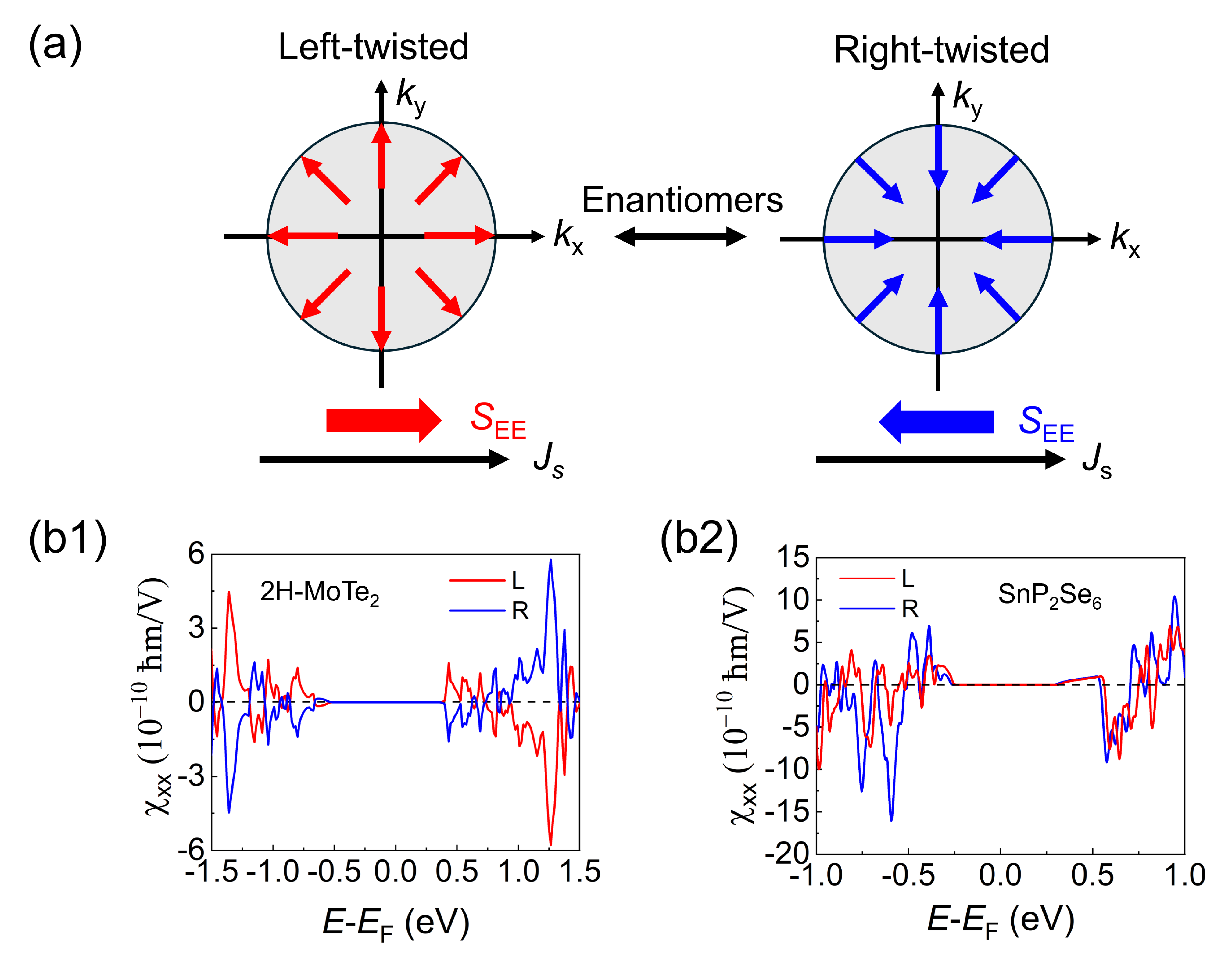}
\caption{\label{2} (a) Schematic illustration of the reversal of radial Edelstein spin accumulation between two bilayer structures with opposite relative twist angle. (b1) and (b2) Calculated radial Edelstein coefficients ($\chi_{xx}=\chi_{yy}$) for directly twisted bilayers of 2H-MoTe$_2$ and SnP$_2$Se$_6$ at opposite twist angles of $\pm21.79^\circ$, respectively. L and R denote the left-twisted and right-twisted configurations, respectively, following the convention in Fig.~\ref{1}(b).}
\end{figure}

To identify the symmetry conditions for chirality-switchable radial Edelstein responses, we classify the point groups of twisted bilayers derived from symmorphic layer groups. Among the resulting chiral point groups, only \(D_3\), \(D_4\), and \(D_6\) enforce an isotropic pure radial Edelstein response. Their \(C_{nz}\) symmetries (\(n=3,4,6\)) impose in-plane isotropy, while the additional in-plane \(C_{2\parallel}\) rotations eliminate the tangential component, yielding $\chi_{xx}=\chi_{yy}\equiv\chi_R$ and 
$\chi_{xy}=\chi_{yx}=0$. Thus, an in-plane electric field induces a spin accumulation parallel to the field, with the tangential Rashba–Edelstein response forbidden by symmetry (see SM for the other symmetry-allowed tensor forms \cite{SM}).

Importantly, structural chirality reversal reverses the pure radial Edelstein coefficient (see Fig.~\ref{2}(a)). Since spin accumulation and the electric field transform as axial and polar vectors, respectively, the Edelstein susceptibility tensor obeys $\boldsymbol{\chi}'=\det(R)R\boldsymbol{\chi}R^T$ under a three-dimensional orthogonal spatial transformation $R$. For an isotropic pure radial response, the in-plane tensor takes the form $\boldsymbol{\chi}_{\parallel}=\chi_R I_2$, where $I_2$ is the two-dimensional identity matrix. Under any improper spatial operation preserving the layer plane, the in-plane tensor transforms as $\boldsymbol{\chi}'_{\parallel}=-Q\boldsymbol{\chi}_{\parallel}Q^T=-\chi_R I_2$, where $Q$ is the in-plane orthogonal part of $R$. Consequently, $\chi_R(+\theta)=-\chi_R(-\theta)$ for the two structural enantiomers. Our classification identifies 6 and 10 symmorphic parent layer groups enabling such chirality-switchable pure radial Edelstein responses through direct twisting ($P=C_z(\theta)$) and mirror-assisted twisting ($P=C_z(\theta)M_z$), respectively (see Tables S2 and S3 of the SM\cite{SM}).

We demonstrate these symmetry predictions using first-principles calculations for directly twisted bilayers of 2H-MoTe$_2$ and SnP$_2$Se$_6$. Monolayer 2H-MoTe$_2$ (layer group No.~78,
point group $D_{3h}$) is an achiral direct-gap semiconductor
with strong spin--orbit coupling and rich valley physics%
~\cite{Ruppert2014,Arora2016}. The opposite-twist configurations, constructed at a twist-angle magnitude of $21.79^\circ$ without additional interlayer sliding, are related by the horizontal mirror operation $M_z$ and both possess $D_3$ symmetry, enforcing the isotropic pure radial Edelstein response. As shown in Fig.~\ref{2}(b1), reversing the twist angle reverses the sign of the calculated radial Edelstein coefficient, in agreement with our symmetry prediction.
By contrast, monolayer SnP$_2$Se$_6$ is chiral and symmorphic
(layer group No.~67, point group $D_3$)%
~\cite{7nss-37z7,Zhu2023SnP2Se6,47ch-dfbz}.
The directly twisted bilayers also have $D_3$ symmetry, which
allows only a radial Edelstein response. Since the opposite-twist configurations are not structural enantiomers,
symmetry does not require their radial Edelstein coefficients to have
opposite signs. Consistent with this, the two calculated $\chi_{xx}$
curves are neither identical nor related by an overall sign reversal
[Fig.~\ref{2}(b2)]. These contrasting examples demonstrate that the symmetry-enforced reversal of the radial Edelstein response originates from the enantiomeric relation between the two structures, rather than from the reversal of the twist angle itself. Conversely, the absence of such a sign reversal may provide a means of identifying intrinsic monolayer chirality in symmorphic systems twisted about a common symmetry origin.

\begin{figure}[ht]
\includegraphics[scale = 0.25 ]{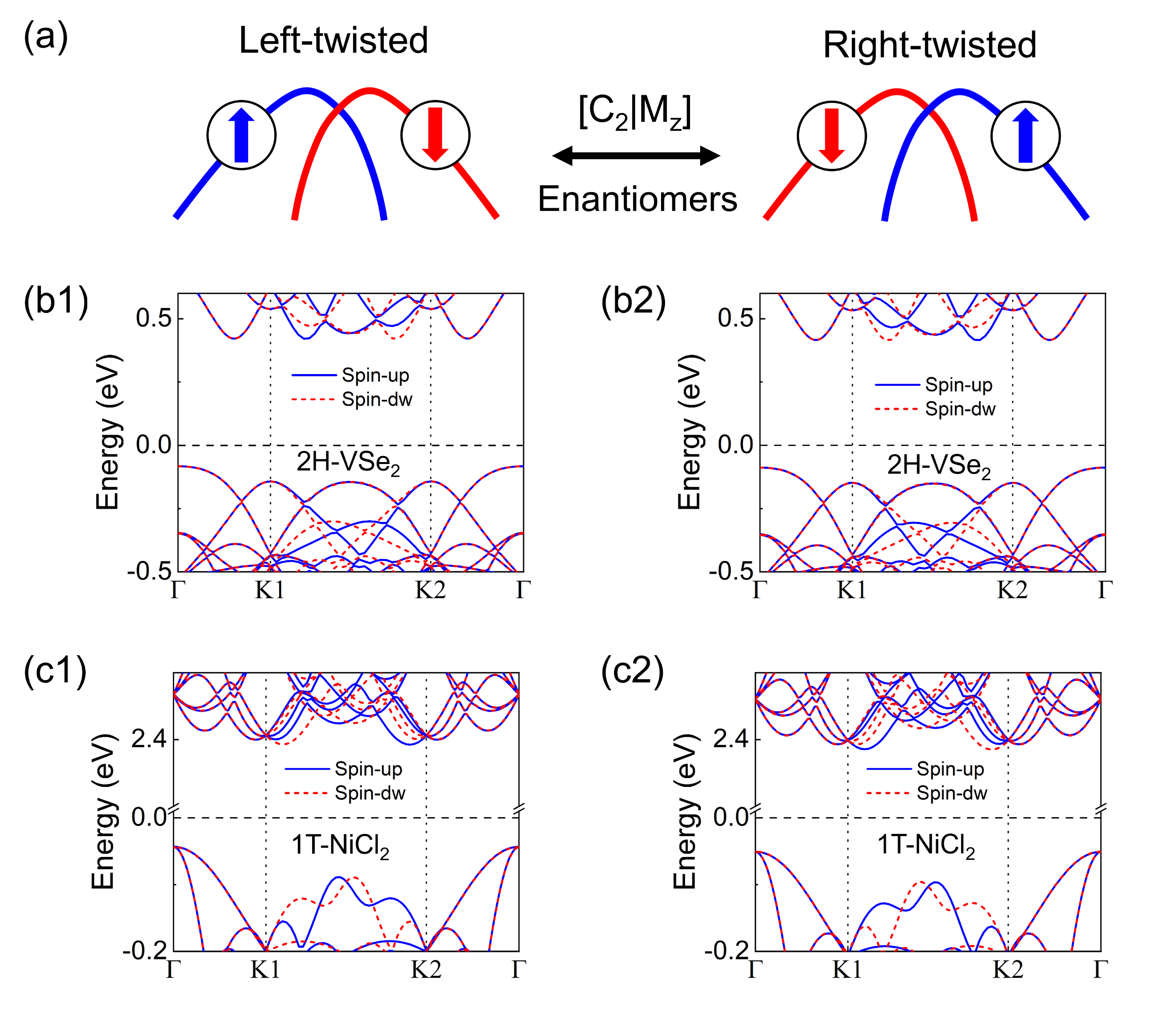}
\caption{\label{3} (a) Schematic of the reversal of altermagnetic spin splitting upon
twist reversal, as enforced by $[C_2|M_z]$, which relates the two
opposite-twist magnetic configurations.
(b1,b2) and (c1,c2) show the calculated spin-resolved bands of
mirror-assisted twisted 2H-VSe$_2$ and 1T-NiCl$_2$ bilayers, respectively, with
the left and right twists shown in that order. The twist angles are
$\pm21.79^\circ$ (see the SM for crystal structures). For each
material, both twists are calculated in the same magnetic configuration,
with intralayer ferromagnetic and interlayer antiferromagnetic order.
The bands are spin degenerate along $\Gamma$--$K_1$ and
$\Gamma$--$K_2$, where $K_1=(2/3,1/3)$ and $K_2=(-1/3,1/3)$. }
\end{figure}

\textcolor{blue}{Twist-switchable altermagnetism}——Besides Edelstein spin accumulation, changing the chirality by twisting can also switch the altermagnetic spin splitting. Two ferromagnetic layers coupled antiferromagnetically can develop nonrelativistic altermagnetic spin splitting upon twisting~\cite{Liu2022,Smejkal2022,twistAM2,twistAM4}. In this setting, the layer-exchanging symmetry $[C_2|C_{2\parallel}]$ maintains magnetic compensation, while the breaking of $[C_2|I]$ and $[C_2|M_z]$ permits spin splitting. Here $C_2$ flips the spin, and $C_{2\parallel}$, $I$, and $M_z$ act in real space. The compatible chiral point groups in our classification are $C_2$ with an in-plane axis, $D_2$, $D_3$, $D_4$, and $D_6$ (Tables~S2 and S3 of the SM~\cite{SM}).

Previous studies have proposed switching altermagnetic spin splitting
through ferroelectric or ferroelastic degrees of freedom%
~\cite{Duan2025,Gu2025,F2,Zhu2025FEAM,Huang2025Ferroelastic,
Ding2025Ferroelastic,Peng2026Ferroelastic,Huang2026SpinFerroelastic,
Han2026Antiferroelastic}. Here we show that reversing the twist
reverses the signed nonrelativistic spin splitting when the two
structures are related by the horizontal mirror $M_z$ and the
magnetic moment on each layer retains its orientation.
For both twist angles, we take the top layer to be spin up and the
bottom layer spin down along a common spin axis. The mirror exchanges
the layers, and a spin-space rotation $C_2$ by $\pi$
about an axis perpendicular to the common spin axis then flips both
moments, restoring the chosen spin direction on each layer
[Fig.~\ref{3}(a)].
In the absence of spin--orbit coupling, the combined operation
$[C_2|M_z]$ maps each eigenstate to an equal-energy state with opposite
spin in the other bilayer. The in-plane momentum $\mathbf{k}$ is
unchanged because $M_z$ acts only on the out-of-plane coordinate.
Ordering the levels by energy within each spin channel gives
$E_{n,\sigma}(-\theta,\mathbf{k}) =
E_{n,\bar{\sigma}}(+\theta,\mathbf{k})$,
where $\sigma\in\{\uparrow,\downarrow\}$ labels the spin channel
and $\bar{\sigma}$ denotes the opposite spin. The corresponding states therefore have opposite spin polarizations,
and the exchange of the two spin spectra reverses the signed splitting
$E_{n,\uparrow}-E_{n,\downarrow}$ at each $\mathbf{k}$
(see Sec IV in SM~\cite{SM} for the derivation).

The mirror-assisted twisting scheme introduced above provides a direct
way to realize this switching mechanism. Before twisting, we construct
the upper layer from the mirror image of the parent monolayer. The
resulting structures at $+\theta$ and $-\theta$ are then related by
$M_z$ without additional interlayer sliding. For the same layer-resolved
antiferromagnetic order, the two magnetic configurations are therefore
related by $[C_2|M_z]$. Within each bilayer, the layer-exchanging
in-plane twofold rotation, combined with a spin flip, enforces magnetic
compensation. When the bilayers support altermagnetic spin splitting,
reversing the twist exchanges the two spin spectra at each in-plane
momentum and reverses the signed splitting. Using the symmetry criteria
above, we identify 22 symmorphic parent layer groups compatible with
this mechanism (Table~S3 of the SM~\cite{SM}).

We test the prediction with mirror-assisted twisted bilayers of
2H-VSe$_2$ and 1T-NiCl$_2$. Monolayer 2H-VSe$_2$ has trigonal-prismatic coordination
(layer group No.~78, point group $D_{3h}$)
and is predicted to be ferromagnetic~\cite{Li2014VSe2,Tong2016VSe2}.
Monolayer 1T-NiCl$_2$ has octahedral coordination
(layer group No.~72, point group $D_{3d}$)
and a predicted ferromagnetic ground state~\cite{Ni2021NiCl2}.
For both materials, we compare twist angles of $\pm21.79^\circ$ with
the same layer-resolved antiferromagnetic order. As can be seen, the calculated spin-up branches at $+\theta$ coincide with
the spin-down branches at $-\theta$, and vice versa, consistent with
the symmetry-predicted reversal of the signed nonrelativistic spin
splitting throughout the Brillouin zone [Fig.~\ref{3}(b1)--(c2)]. These results demonstrate that appropriately designed twisted magnetic bilayers can exhibit opposite nonrelativistic spin splitting for opposite structural chiralities, establishing twist chirality as a structural degree of freedom for controlling altermagnetic electronic states.

\textcolor{blue}{Summary}——In summary, we establish a symmetry framework for designing twisted homobilayers with reversible structural chirality and determining how chirality reversal controls spin responses. \textcolor{black}{Direct twisting guarantees the chirality correspondence for achiral parent monolayers with fixed-point improper symmetries, whereas mirror-assisted twisting provides a universal correspondence independent of parent-layer chirality and symmorphicity. The twist-angle robustness of bilayer point groups derived from symmorphic parents further enables predictable symmetry-based design of spin responses.} Structural chirality reversal not only switches the sign of the pure
radial Edelstein response in nonmagnetic $D_3$, $D_4$, and $D_6$
bilayers, but also globally reverses signed nonrelativistic spin
splitting in horizontal-mirror-related collinear altermagnets without changing magnetic order. First-principles calculations on 2H-MoTe\(_2\), SnP$_{2}$Se$_{6}$, 2H-VSe\(_2\), and 1T-NiCl\(_2\) confirm these predictions.

The experimental feasibility of our strategy is supported
by recent advances in \textit{in situ} interlayer rotation
\cite{Yang2020Twistronics,Curreli2026,Zhang2026Twisting},
including demonstrations of both clockwise and
counterclockwise angular motion, as well as the
experimental realization of large-angle commensurate
moir\'e structures, exemplified by twisted WSe$_2$
bilayers at $\theta \approx 21.8^\circ$
\cite{Li2024Commensurability}.

Our results thus not only establish when reversing the twist angle reverses structural chirality but also show how this change in handedness can be used to control spin responses. Because the underlying principles are dictated by symmetry rather than microscopic details, the same strategy can in principle be extended to other electronic, optical, and transport responses with well-defined transformation properties under chirality reversal, providing a symmetry-guided route toward multifunctional chiral quantum materials.

\textit{Note}——Shortly before submission, a related preprint about radial Edelstein effect in twisted bilayers appeared\cite{perezpatricio2026chiralityinducedspinorbitalrashbaedelstein} .  

\textcolor{blue}{Acknowledgment}——This project was supported by the European Union Graphene Flagship project 2DSPIN-TECH (grant agreement No. 101135853), SFB 1277 (Project-ID 314695032), and the German Research
Foundation (DFG) as part of the German Excellence
Strategy– EXC3112/1– 533767171 (Center for Chiral
Electronics).

%
\end{document}